\documentclass{internoise2026}
\usepackage{float} 

\begin{document}

\title{Pretrained RPM-Scheduled Feedforward Control for Engine Order Noise}

\maketitle

\ifcase 2 

\or 

  \begin{flushleft}
    GivenName FamilyName

    \institution[]{%
      mail@example.com\\
      Institution name\\
      Full address Line 1\\
      Full address Line 2
    }
  \end{flushleft}

\or 

  \begin{flushleft}
    Yushu Qian,
    Xu Zheng,\markcorresponding{}
    Xuexian Liu,
    Wenxuan Xu,
    Zhicheng Zhang

    \correspondingemail{zhengxu@zju.edu.cn}

    \institution[]{%
      Zhejiang University\\
      866 Yuhangtang Rd, Hangzhou 310058, China
    }
  \end{flushleft}

\or 

  \begin{flushleft}
    GivenName FamilyName,\markinstitution{1}
    GivenName FamilyName,\markpresenting{1,2}
    GivenName FamilyName\markcorresponding{2}

    \correspondingemail{mail1@example.com}
    \presentingemail{mail2@example.com}

    \begin{multicols}{2}
    \institution[1]{%
      Institution name\\
      Full address Line 1\\
      Full address Line 2
    }
    \institution[2]{%
      Institution name\\
      Full address Line 1\\
      Full address Line 2
    }
    \end{multicols}
  \end{flushleft}

\fi

\smallskip
\begin{abstract}

Adaptive notch FxLMS algorithms are widely employed for active control of vehicle interior engine noise. However, under non-stationary conditions involving rapid speed variations, these algorithms suffer from slow convergence and limited RPM tracking capability. Furthermore, their reliance on error microphone signals renders them susceptible to uncorrelated disturbances at the error sensor. To address these limitations, this paper proposes a pretrained RPM-scheduled feedforward control strategy that decouples weight optimization from the real-time control loop. Optimal control weights are determined offline at discrete steady-state engine speeds using the adaptive notch FxLMS algorithm, constructing an RPM-indexed weight library. During online operation, the instantaneous phase of each target engine order is extracted from the primary noise via synchronous I/Q demodulation, and control weights are obtained by interpolating within the weight library according to real-time RPM, without requiring error microphone feedback. Simulation results demonstrate that the proposed method achieves noise reduction comparable to that of the adaptive notch FxLMS algorithm under steady-state conditions, while delivering significantly superior performance under non-stationary conditions such as wide-open-throttle acceleration, where conventional adaptive algorithms suffer from pronounced convergence lag.
\end{abstract}

\section{Introduction}

As automotive technology advances and vehicle electrification accelerates, consumer demands for vehicle noise, vibration, and harshness (NVH) performance have grown considerably. Conventional passive noise control measures, such as acoustic insulation and damping materials, are effective at attenuating mid-to-high frequency noise but become increasingly costly when targeting low-frequency components below approximately 500~Hz \cite{Elliott1993,Fahy2007}. Active noise control (ANC) technology addresses this limitation by generating a secondary sound field of equal amplitude and opposite phase to the target noise, thereby achieving effective low-frequency attenuation through destructive acoustic interference. As a compact and cost-efficient complement to passive approaches \cite{Kuo2002}, ANC has been widely adopted in consumer electronics \cite{Shen2022,Ang2017}, industrial facilities \cite{Ying2019,Deng2024}, aircraft cabins \cite{Solanki2026,Dimino2022}, and vehicle interiors \cite{Wang2025,Zhou2023}.

Among the various noise sources in passenger vehicles, engine noise is a dominant contributor to the interior sound field in both internal combustion engine (ICE) vehicles and plug-in hybrid electric vehicles (PHEVs). This noise arises primarily from periodic combustion excitation and the reciprocating motion of the piston--crank mechanism, producing a spectrum dominated by tonal components at integer multiples of the engine firing frequency. Owing to its strong tonal and order-related characteristics, engine noise is particularly amenable to narrowband feedforward ANC approaches. To exploit this harmonic structure, adaptive notch filter algorithms based on the filtered-x least mean square (FxLMS) framework have been extensively studied and deployed \cite{Morgan1992,Hasegawa1992}. In the narrowband formulation, the reference signal for each target engine order is synthesized as a pair of sinusoidal basis functions whose instantaneous frequency tracks the engine RPM via a tachometer signal. The adaptive filter then adjusts the amplitude and phase of each harmonic component to minimize the residual signal at the error microphones. This approach offers high computational efficiency and strong frequency selectivity, performing well under steady-state conditions where the engine speed varies slowly.

Nevertheless, the conventional adaptive notch FxLMS algorithm faces two inherent limitations in practical deployment. First, under non-stationary conditions involving rapid RPM variations, such as wide-open-throttle (WOT) acceleration, the algorithm requires a finite convergence time to track changes in the optimal control weights. When the engine speed sweeps rapidly, the filter coefficients consistently lag behind the true optimum, resulting in degraded noise reduction or even transient noise amplification. Second, because the algorithm relies on error microphone signals for real-time weight updates, the error signal is susceptible to contamination by non-target acoustic sources. In practical vehicle environments, passenger speech, door-slam impacts, and other transient events are captured by the error microphones, corrupting the gradient estimate used for weight adaptation. Such uncorrelated disturbances degrade steady-state noise reduction or, in extreme cases, cause filter divergence, thereby limiting system robustness in complex acoustic environments.

To improve non-stationary performance, several enhanced adaptive strategies have been proposed. Huang et al. \cite{Huang2012} proposed a variable step-size FxLMS (VSS-FxLMS) algorithm that dynamically adjusts the step-size factor based on the error signal amplitude, outperforming conventional FxLMS and FxRLS under non-stationary conditions. Bo et al. \cite{Bo2014} introduced momentum LMS theory into the FxLMS framework, proposing the filtered-x weighted accumulated LMS (FXWALMS) algorithm with a variable momentum factor that exploits historical gradient information to accelerate convergence while improving steady-state performance. Ferrari et al. \cite{Ferrari2023} addressed the high rates of frequency variation during rapid RPM transients by proposing a convergence gain scheduling strategy based on secondary path eigenvalues, dynamically adjusting the step-size parameter according to the current control frequency. To mitigate the adverse effects of uncorrelated disturbances in the error signal, Sun and Kuo \cite{Sun2007} analyzed the degradation of steady-state performance caused by uncorrelated disturbances at the error sensor and proposed a cascading adaptive filter structure with an auxiliary filter to separate uncorrelated components from the error signal. Akhtar and Mitsuhashi \cite{Akhtar2011} further proposed a hybrid ANC system comprising feedforward, feedback, and auxiliary adaptive filters, where the auxiliary filter isolates coherent and uncorrelated components in the error signal, enabling decoupled control of target noise and uncorrelated disturbances. Chang et al. \cite{Chang2018} proposed stripping out-of-band disturbances from each frequency channel of the error signal using a delayless bandpass filter bank before adaptive updating, so that each notch filter receives only the residual signal near its target frequency. Although these methods yield improvements within their respective domains, they fundamentally still rely on error microphone signals for online weight updating, leaving the core limitations of convergence lag, limited RPM tracking capability, and sensitivity to non-target acoustic sources collectively unresolved.

To overcome the above limitations, this paper proposes a pretrained RPM-scheduled feedforward control strategy that decouples weight optimization from the real-time control loop. The method comprises an offline training stage and an online control stage. In the offline stage, the adaptive notch FxLMS algorithm is run to convergence at a set of discrete steady-state engine speeds to extract the optimal control weights, constructing an RPM-indexed weight library. In the online stage, the instantaneous phase of each target engine order is extracted from the primary noise signal using a synchronous I/Q demodulation-based order phase estimator. The corresponding reference signals are then generated, and control weights are obtained by interpolating between adjacent entries in the weight library according to real-time RPM, yielding the control output. Since the entire online process requires no error microphone participation in weight updating, the proposed strategy is inherently immune to both adaptive convergence delays and error signal contamination.

The remainder of this paper is organized as follows. Section 2 formulates the narrowband feedforward control problem and describes the proposed RPM-scheduled strategy and order phase estimation method in detail. Section 3 presents the simulation setup and results analysis. Section 4 provides conclusions and directions for future work.

\section{Pretrained RPM-Scheduled Feedforward Control System}

\subsection{Offline Weight Library Construction}

\begin{figure}[htbp!]
  \centering
  \includegraphics[width=0.70\linewidth]{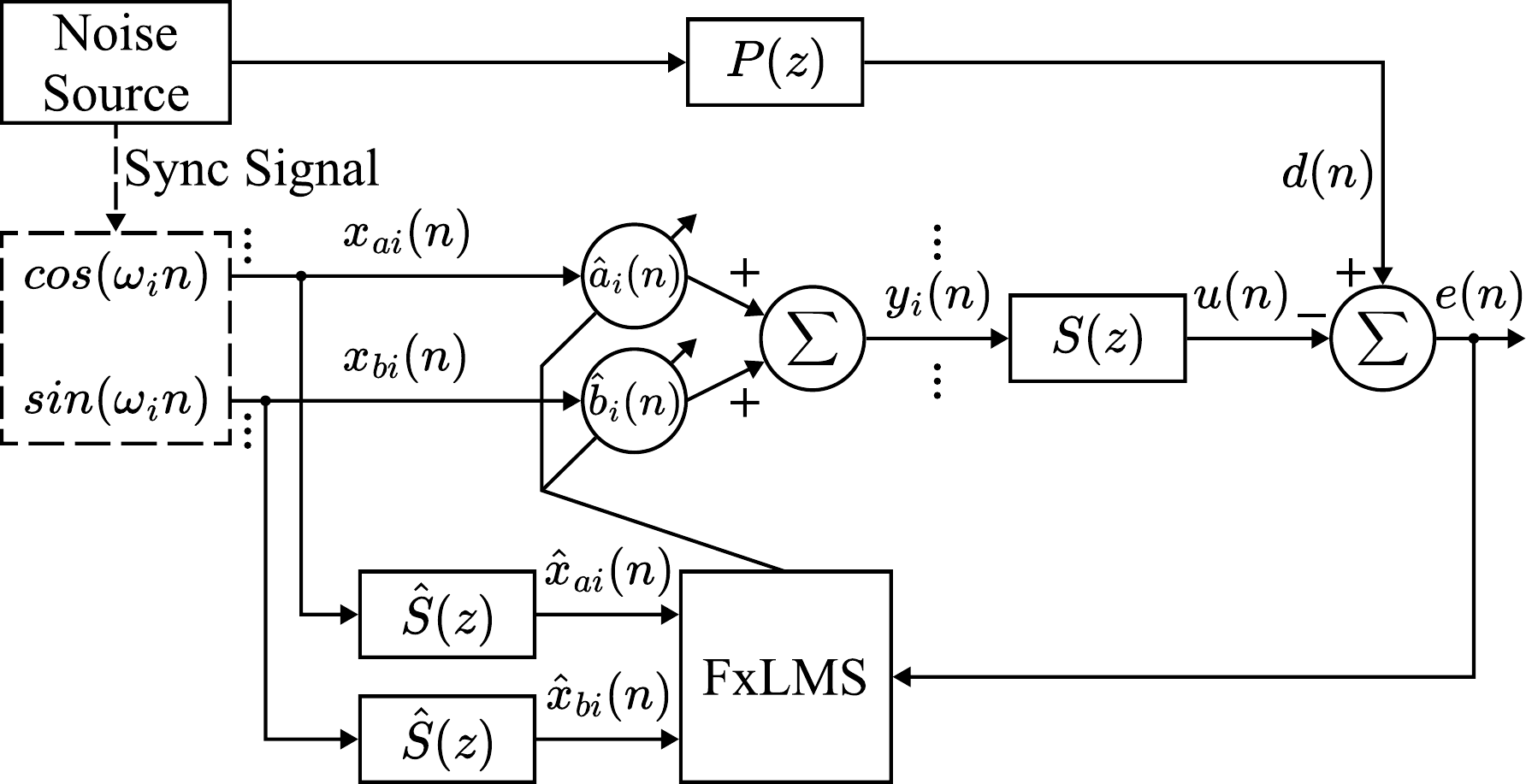}
  \caption{Block diagram of the adaptive notch FxLMS algorithm.}
  \label{fig:offline_fxLMS}
\end{figure}

Constructing an RPM-indexed weight library is the foundational step of the proposed method. The block diagram of the adaptive notch FxLMS algorithm used for offline training is shown in Figure~\ref{fig:offline_fxLMS}.

Engine noise contains strong periodic components associated with the cyclic combustion process and the reciprocating motion of the piston and crankshaft. The frequency of the $i$th engine order is determined by the engine speed $\Omega$ and the corresponding order number $q_i$ as
\begin{equation}
f_i = \frac{\Omega}{60} q_i,
\label{eq:fi}
\end{equation}
where $\Omega$ is the engine speed in revolutions per minute and $q_i$ denotes the engine order number. For a four stroke, four cylinder engine, the fundamental firing component occurs at the second engine order, while its harmonics occur at higher even orders.

During offline training, the engine speed is fixed at each training state, and the angular phase of the $i$th order can therefore be expressed as
\begin{equation}
\theta_i(n) = 2\pi f_i \frac{n}{f_s},
\label{eq:theta_i}
\end{equation}
where $f_s$ is the sampling frequency. The corresponding tonal component of the primary disturbance can be represented as
\begin{equation}
d_i(n) = D_i \sin\!\left(\theta_i(n)+\phi_{d,i}\right),
\label{eq:di}
\end{equation}
where $D_i$ and $\phi_{d,i}$ denote the amplitude and phase of the primary disturbance, respectively.

In the adaptive notch FxLMS algorithm, a pair of orthogonal sinusoidal signals is generated for each controlled engine order:
\begin{equation}
\left\{
\begin{aligned}
x_{ai}(n) &= \sin\!\left(\theta_i(n)\right), \\
x_{bi}(n) &= \cos\!\left(\theta_i(n)\right).
\end{aligned}
\right.
\label{eq:reference_pair}
\end{equation}
The control signal for the $i$th order is then obtained by weighting the two orthogonal reference components:
\begin{equation}
y_i(n)
=
a_i(n)x_{ai}(n)
+
b_i(n)x_{bi}(n),
\label{eq:yi_ab}
\end{equation}
where $a_i(n)$ and $b_i(n)$ are the adaptive control weights. Since the reference pair contains only the target tonal component, the two scalar weights determine the amplitude and phase of the control signal without changing its frequency.

Using the auxiliary angle identity, Equation~\ref{eq:yi_ab} can equivalently be written as
\begin{equation}
y_i(n)
=
A_i^c(n)
\sin\!\left(
\theta_i(n)+\psi_i(n)
\right),
\label{eq:yi_aux}
\end{equation}
where
\begin{equation}
A_i^c(n)
=
\sqrt{
a_i^2(n)+b_i^2(n)
},
\qquad
\psi_i(n)
=
\operatorname{atan2}
\!\left(
b_i(n),a_i(n)
\right).
\label{eq:amp_phase}
\end{equation}
Here, $A_i^c(n)$ and $\psi_i(n)$ represent the amplitude and phase adjustment introduced by the control weights. The FxLMS algorithm updates $a_i(n)$ and $b_i(n)$ using the error signals and the reference signals filtered by the estimated secondary paths. At convergence, the resulting weight pair produces a secondary sound that minimizes the residual error after propagation through the secondary path.

For a multichannel system, an independent pair of control weights is associated with each combination of controlled engine order and secondary source. The converged weights obtained by offline FxLMS adaptation at each discrete engine speed are stored to construct the control weight library used by the proposed fixed-filter controller.

\begin{figure}[htbp!]
  \centering
  \includegraphics[width=0.95\linewidth]{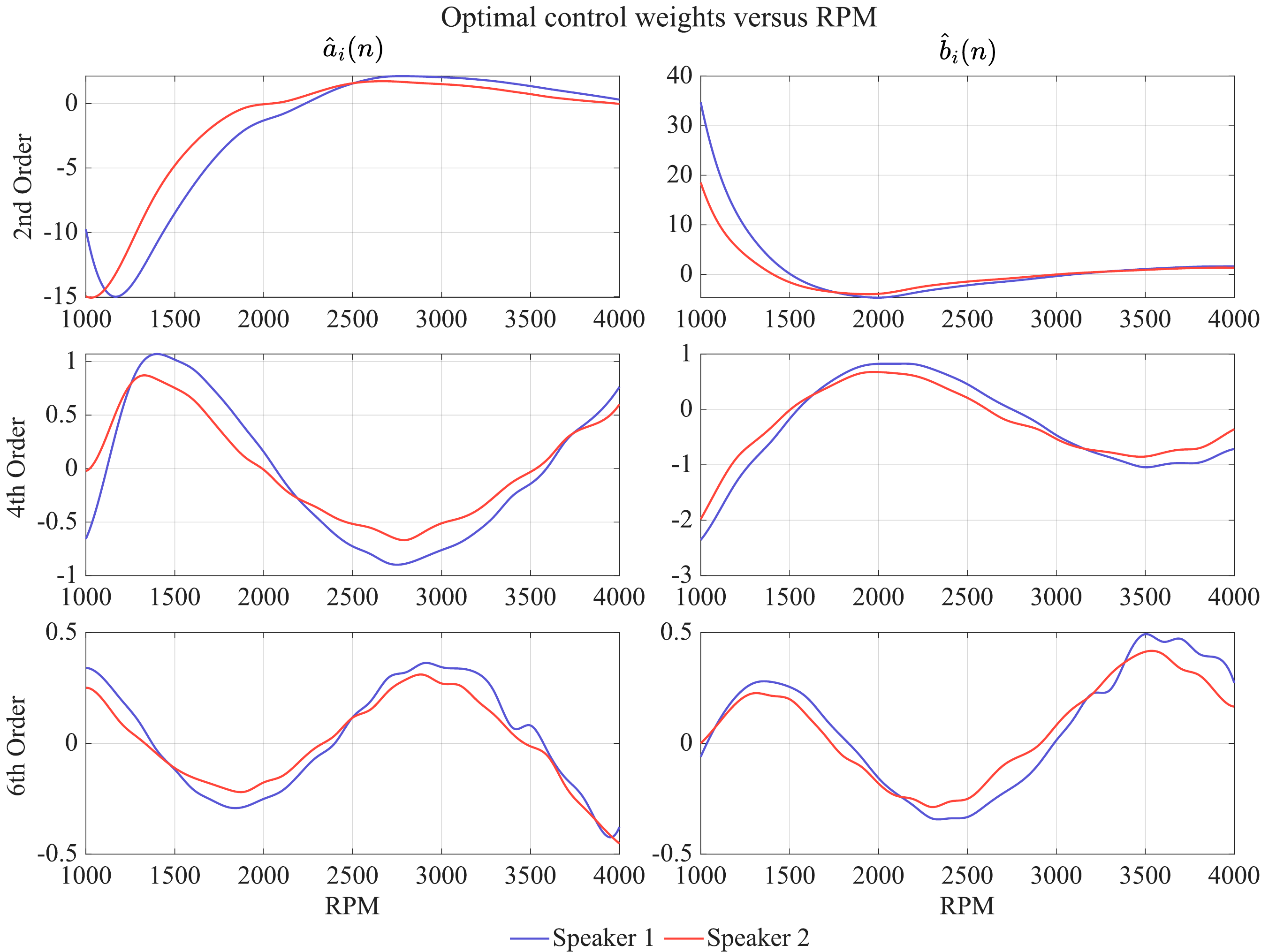}
  \caption{Optimal control weights versus engine speed.}
  \label{fig:weight_vs_rpm}
\end{figure}

At a given steady-state RPM $\Omega$, the optimal weight matrix $\mathbf{W}^{\ast}(\Omega)$ is jointly determined by the amplitude and phase characteristics of the target orders and by the secondary-path frequency response at the corresponding frequencies. As RPM varies continuously, the target-order frequencies shift smoothly. Since the secondary path is a linear time-invariant system, its gain and phase responses are continuous functions of frequency. Consequently, the optimal amplitude and phase compensation for each target order vary smoothly with RPM, establishing a smooth mapping from RPM to $\mathbf{W}^{\ast}(\Omega)$. Based on this continuity, the proposed method records converged optimal weights at discrete RPM grid points to construct the library $\mathcal{W}$. During online operation, linear interpolation between adjacent RPM nodes approximates the true optimum at untrained speeds. Figure~\ref{fig:weight_vs_rpm} shows representative optimal weight trajectories versus RPM obtained from offline training, confirming the smoothness of this mapping.

\subsection{Online RPM-Scheduled Feedforward Control}

\begin{figure}[htbp!]
  \centering
  \includegraphics[width=0.7\linewidth]{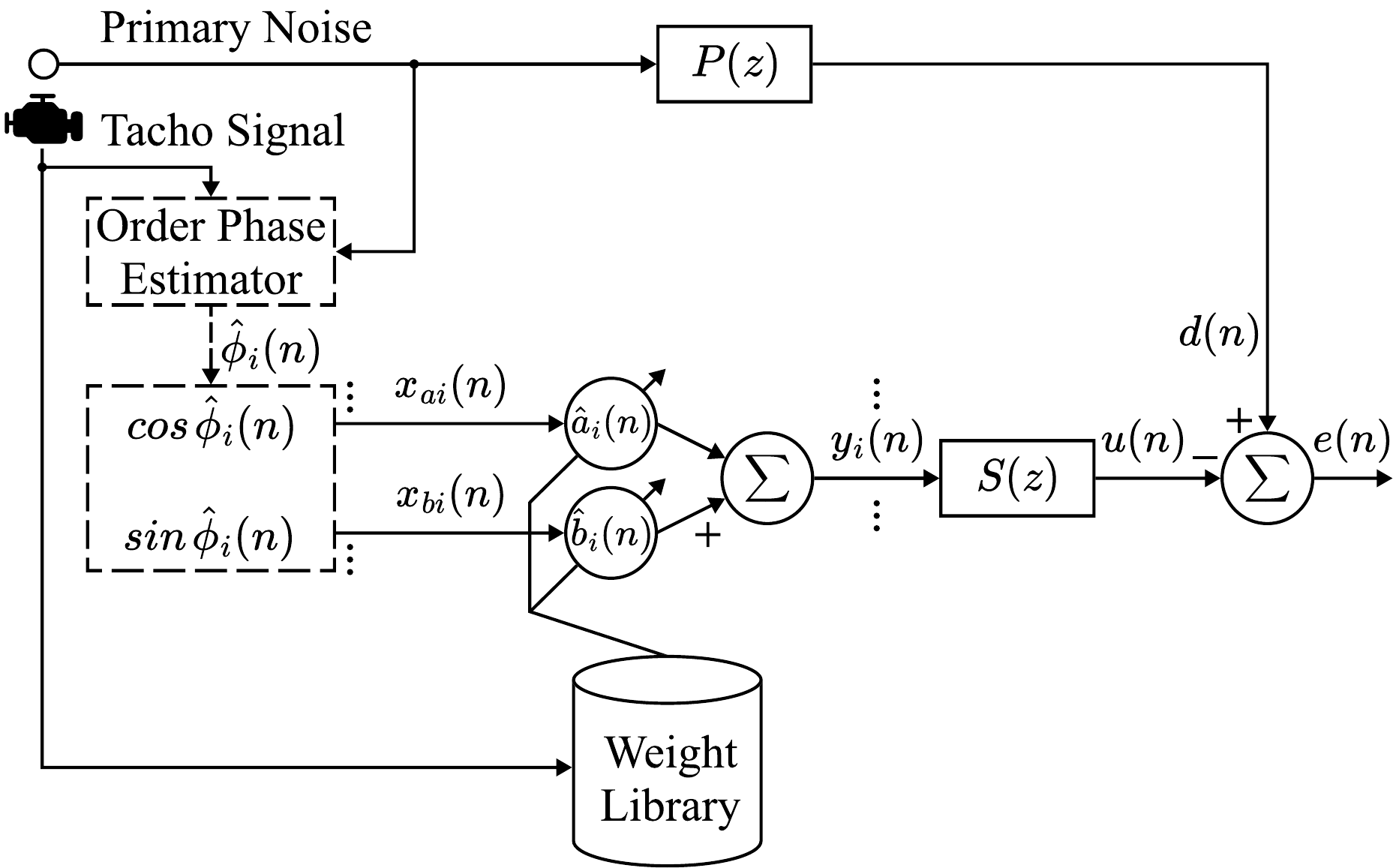}
  \caption{Block diagram of the pretrained RPM-scheduled feedforward control system.}
  \label{fig:online_framework}
\end{figure}

Figure~\ref{fig:online_framework} illustrates the online control framework of the pretrained feedforward system. After constructing the RPM-weight library $\mathcal{W}$ offline, the online stage executes the following procedure at each sampling instant: (i) the instantaneous phase of each target engine order is extracted from the primary noise signal via a synchronous I/Q demodulation-based order phase estimator, from which the sine and cosine reference signals are generated; (ii) the current control weight matrix is obtained by lookup-table interpolation in the weight library according to the instantaneous RPM; and (iii) the control output for each loudspeaker channel is computed as the matrix product of the weight matrix and reference signal vector. Since the entire online process requires no error microphone participation in weight updating, the key challenge shifts from real-time optimal weight search to ensuring frequency and phase consistency between the reference signals and the target-order noise.

\begin{figure}[htbp!]
  \centering
  \includegraphics[width=0.7\linewidth]{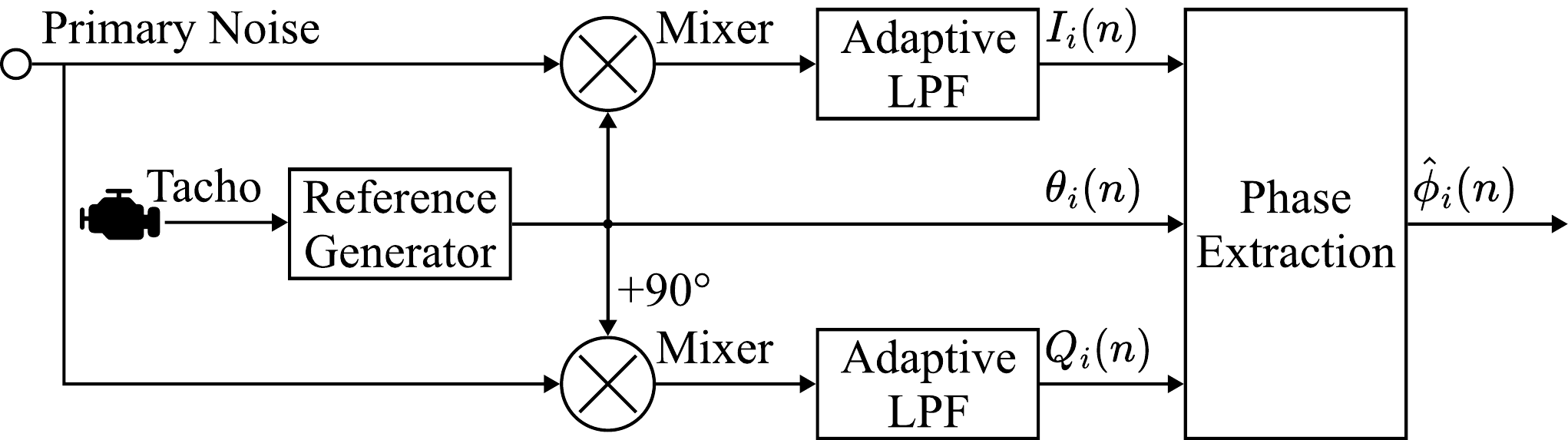}
  \caption{Block diagram of the proposed order phase estimator via synchronous I/Q demodulation.}
  \label{fig:phase_estimator}
\end{figure}

The order phase estimation employed here is based on synchronous I/Q demodulation, which can be viewed as an RPM-synchronous digital phase-sensitive detection process. The method multiplies the noise signal by matched-frequency quadrature reference signals and applies low-pass filtering to extract the complex baseband component of the target order, from which the instantaneous phase is recovered via the argument of the complex baseband. This technique provides robust phase-sensitive detection of narrowband periodic components and can reliably recover phase information even under low signal-to-noise ratio conditions \cite{Zurich2016,Ghaderi2021}. The block diagram of the order phase estimator is shown in Figure~\ref{fig:phase_estimator}.

The algorithm first generates quadrature reference signals for each target engine order from the real-time RPM signal $\Omega(n)$. For the $i$-th target order, the reference phase is obtained by sample-by-sample recursive integration:
\begin{equation}
\theta_i(n) = \theta_i(n-1) + \frac{2\pi q_i\Omega(n)}{60f_s},
\label{eq:theta_update}
\end{equation}
where $f_s$ is the sampling rate. This yields a pair of quadrature reference signals $\cos\!\bigl(\theta_i(n)\bigr)$ and $\sin\!\bigl(\theta_i(n)\bigr)$. The $i$-th order component in the primary noise signal is expressed as
\begin{equation}
d_i(n) = A_i\sin\!\left(\theta_i(n)+\phi_{0,i}(n)\right),
\label{eq:di_online}
\end{equation}
where $A_i$ is the amplitude and $\phi_{0,i}(n)$ is the phase offset relative to the reference phase. Multiplying $d_i(n)$ by the quadrature references and applying a fourth-order Butterworth low-pass filter to reject high-frequency terms yields the in-phase and quadrature components:
\begin{equation}
\begin{aligned}
I_i(n) &= \mathrm{LPF}\!\left\{\frac{A_i}{2}\sin\!\bigl(\phi_{0,i}(n)\bigr)\right\}, \\
Q_i(n) &= \mathrm{LPF}\!\left\{\frac{A_i}{2}\cos\!\bigl(\phi_{0,i}(n)\bigr)\right\}.
\end{aligned}
\label{eq:IQ_components}
\end{equation}
The cutoff frequency of the low-pass filter is set adaptively according to the minimum frequency spacing between adjacent orders to ensure effective separation of adjacent-order baseband components even at low RPM. Combining the in-phase and quadrature components in complex form gives
\begin{equation}
C_i(n)=Q_i(n)+jI_i(n)=\frac{A_i}{2}e^{j\phi_{0,i}(n)}.
\label{eq:complex_baseband}
\end{equation}
The phase offset is then extracted as
\begin{equation}
\phi_{0,i}(n)=\angle C_i(n),
\label{eq:phi0_angle}
\end{equation}
and the instantaneous phase estimate of the $i$-th order is obtained by
\begin{equation}
\hat{\phi}_i(n)=\theta_i(n)+\phi_{0,i}(n).
\label{eq:phi_hat}
\end{equation}
Using the estimated instantaneous phases $\hat{\phi}_i(n)$, the reference signal vector $\mathbf{x}(n)$ is constructed. Concurrently, the two adjacent training RPM points $\Omega_k$ and $\Omega_{k+1}$ satisfying $\Omega_k \leq \Omega(n) < \Omega_{k+1}$ are located in the library $\mathcal{W}$, and the current control weight matrix is obtained by linear interpolation:
\begin{equation}
\begin{aligned}
\mathbf{W}(n) &= (1-\lambda)\mathbf{W}(\Omega_k)+\lambda\mathbf{W}(\Omega_{k+1}), \\
\lambda &= \frac{\Omega(n)-\Omega_k}{\Omega_{k+1}-\Omega_k}.
\end{aligned}
\label{eq:W_interp}
\end{equation}
The control signal vector for all loudspeaker channels is then
\begin{equation}
\mathbf{u}(n)=\mathbf{W}(n)\mathbf{x}(n).
\label{eq:u_matrix}
\end{equation}
This computation involves only a single matrix--vector multiplication with minimal overhead and no dependence on error-signal feedback, enabling sample-by-sample response even under rapidly varying RPM conditions.

\section{Simulation Validation and Results Analysis}

\subsection{Simulation Setup}

The simulation was conducted in MATLAB to evaluate the proposed method against the conventional adaptive notch FxLMS algorithm. The target control orders were the 2nd, 4th, and 6th engine orders, representative of typical harmonic characteristics of a four-cylinder, four-stroke engine. The primary noise signal was synthesized by superposing sinusoidal components at the three target orders with additive Gaussian white noise (variance 0.01) and normalized to unity peak amplitude. The secondary path impulse responses were obtained from real vehicle measurements. Key simulation parameters are summarized in Table~\ref{Tab:sim_params}.

\begin{table}[htbp!]
\caption{Simulation system parameters.}
\label{Tab:sim_params}
\centering
\begin{tabular}{c c}
\hline
\textbf{Parameter} & \textbf{Value} \\
\hline
Sampling rate & 2000 Hz \\
Number of secondary loudspeakers & 2 \\
Number of error microphones & 2 \\
Secondary path model order & 128 \\
Training RPM range & 1000--4000 rpm \\
Training RPM interval & 50 rpm (61 points total) \\
FxLMS step-size $\alpha$ & 0.006 \\
\hline
\end{tabular}
\end{table}

During offline training, $61$ RPM nodes were defined from $1000$ to $4000$~rpm at $50$~rpm intervals. The FxLMS step size was set to $\alpha=0.006$, and $10^5$ samples were simulated at each RPM point. The average of the final $50$ converged weight samples was recorded as the optimal weight for that RPM node, thereby constructing the weight library $\mathcal{W}$.

\subsection{Steady-State Performance Comparison}

Steady-state noise control performance was evaluated at four representative constant-RPM conditions: 1000, 2000, 3000, and 4000~rpm. Each simulation ran for 10~s, with both algorithms inhibited from producing control output during the initial 1~s warm-up period. Spectral analysis of the error signal was performed on the final steady-state segment, using the integrated A-weighted power spectral density (PSD) over the 30--450~Hz band as the noise reduction metric in dBA.

\begin{figure}[htbp!]
  \centering
  \includegraphics[width=0.95\linewidth]{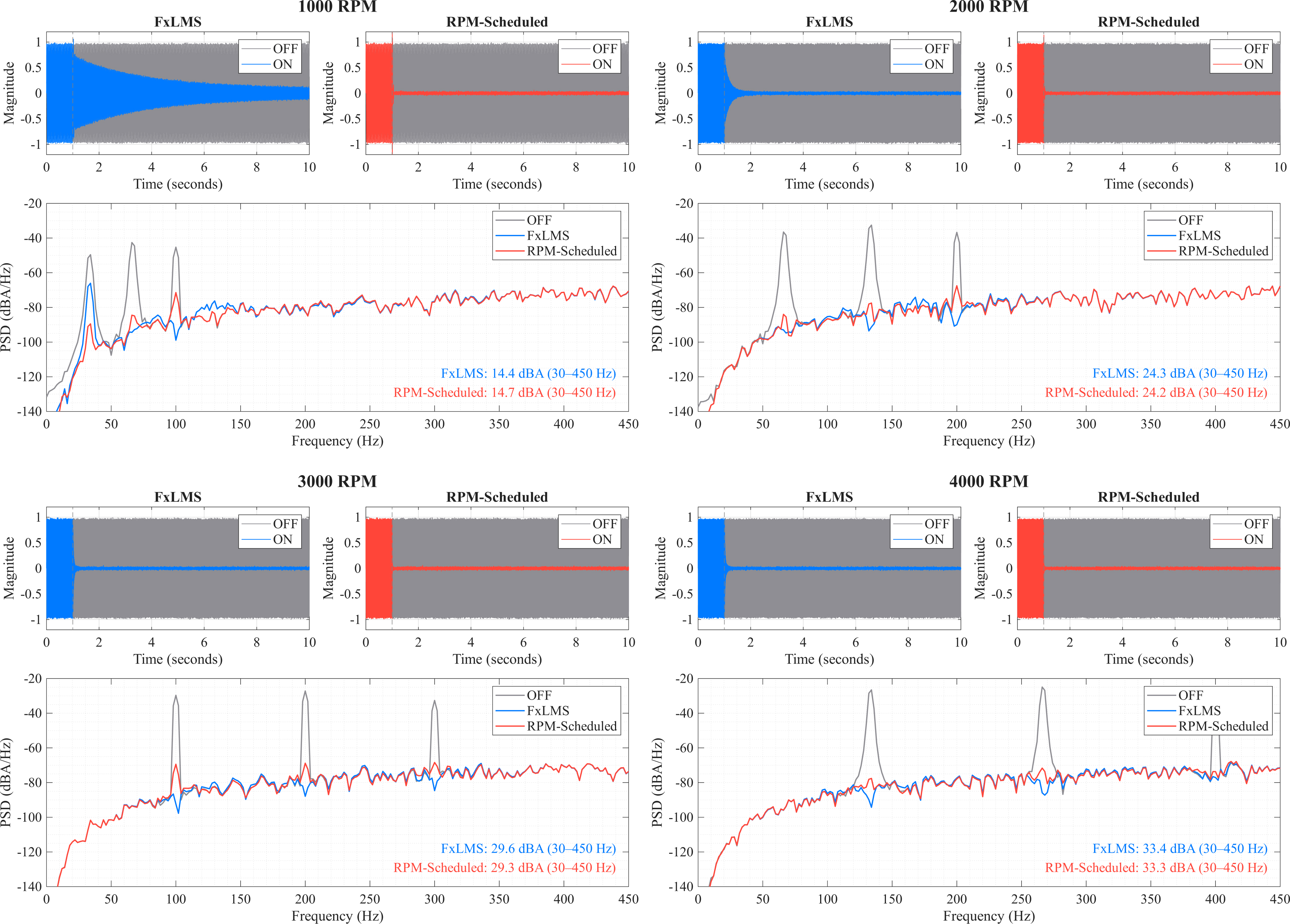}
  \caption{Steady-state performance comparison between the adaptive notch FxLMS algorithm and the proposed RPM-scheduled method.}
  \label{fig:steady_compare}
\end{figure}

Figure~\ref{fig:steady_compare} presents the time-domain error signals and steady-state spectral comparisons at the four RPM points. In the time-domain waveforms, the adaptive notch FxLMS algorithm exhibits a visible convergence transient following control activation, during which the error signal amplitude gradually decays toward the steady-state level. The RPM-scheduled method, by contrast, reaches steady-state almost immediately, as pretrained optimal weights are retrieved directly without iterative adaptation. In the steady-state spectra, both methods achieve effective suppression of the target-order spectral peaks, while non-target frequency bands remain largely unchanged. At 1000~rpm, the adaptive notch FxLMS algorithm yields slightly lower noise reduction owing to slower low-speed convergence; at 2000 and 3000~rpm, the two methods are comparable; and at 4000~rpm, the difference remains within 1~dBA. These results confirm that, under constant-RPM conditions, the proposed RPM-scheduled method achieves noise reduction on par with the conventional adaptive notch FxLMS algorithm.

\subsection{Non-Stationary Performance Comparison}

\begin{figure}[htbp!]
  \centering
  \includegraphics[width=0.95\linewidth]{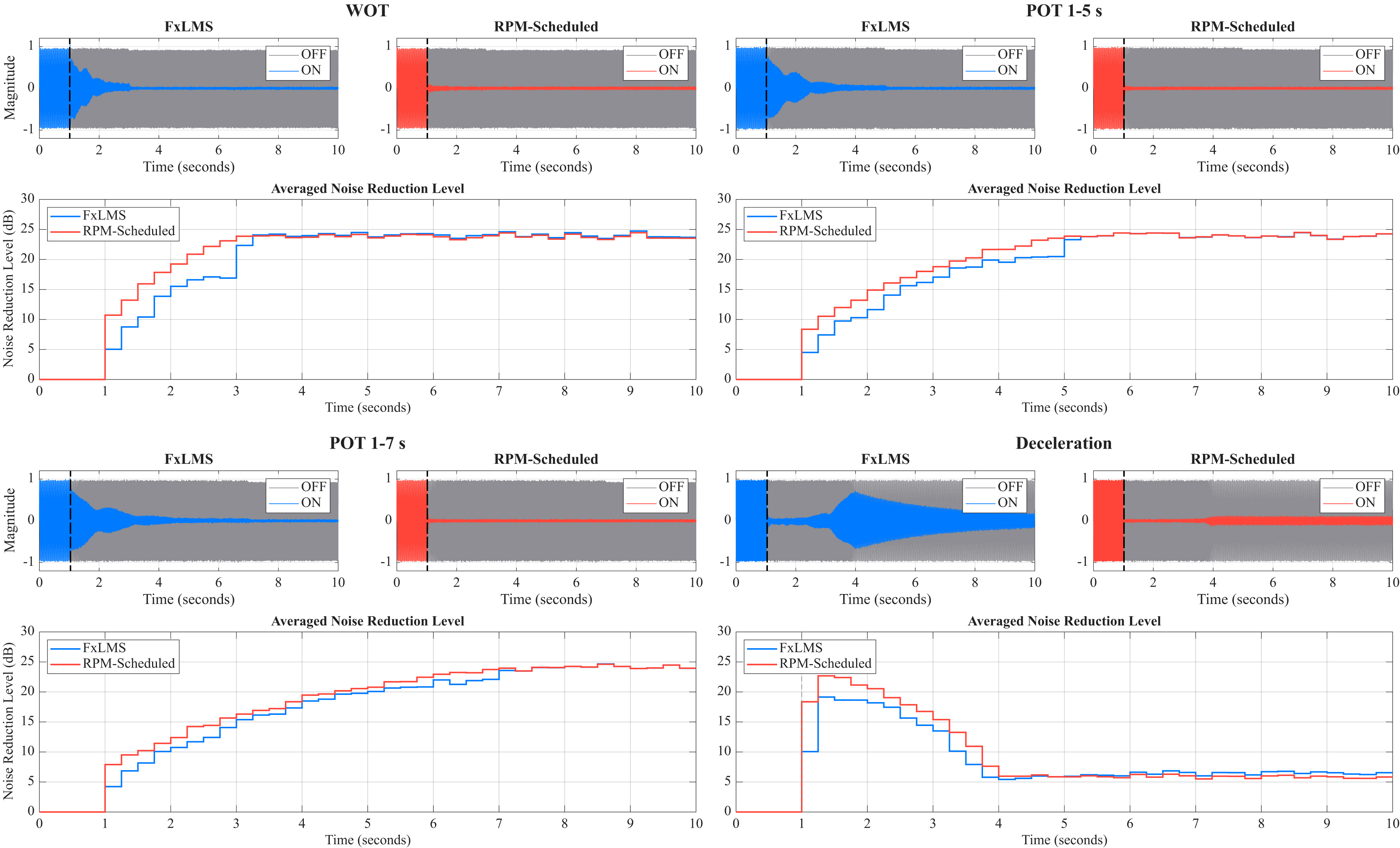}
  \caption{Non-stationary performance comparison between the adaptive notch FxLMS algorithm and the proposed RPM-scheduled method.}
  \label{fig:nonstationary_compare}
\end{figure}

To evaluate the proposed RPM-scheduled method under transient operating conditions, four representative non-stationary RPM profiles were designed: wide-open-throttle acceleration (WOT, linear ramp from 1000 to 4000~rpm over 1--3~s at 1500~rpm/s), partial-throttle acceleration at two ramp rates (POT, 1--5~s and 1--7~s ramps corresponding to 500 and 375~rpm/s, respectively), and deceleration (linear ramp from 4000 to 1000~rpm over 1--4~s). The averaged noise reduction level, computed over every 500 samples, is presented in Figure~\ref{fig:nonstationary_compare} for all four conditions.

Under the WOT condition, where the RPM sweeps from 1000 to 4000~rpm in 2~s at 1500~rpm/s, the FxLMS algorithm exhibits a prolonged convergence transient after control activation. Its noise reduction curve shows a pronounced ramp-up trend, not approaching the steady-state level until well after the RPM sweep completes at approximately 3~s and finally stabilizing around 5~s. This behavior reflects the well-known limitation that adaptive filter weights cannot converge within the finite time available during a rapid RPM sweep, causing control performance to persistently lag behind the instantaneous optimum. By contrast, the RPM-scheduled method achieves near-optimal noise reduction almost immediately upon control activation, with the reduction level rising synchronously with RPM and maintaining a consistent advantage over FxLMS throughout the acceleration phase. This is a direct consequence of the lookup-and-interpolation mechanism, which retrieves near-optimal weights at each sampling instant independently of the RPM rate of change.

Under the two POT conditions, the convergence lag of the FxLMS algorithm is progressively reduced as the RPM ramp rate decreases, reflecting the increased number of effective adaptation steps available per unit frequency shift. Nevertheless, the RPM-scheduled method retains a measurable noise reduction advantage throughout both acceleration profiles. Under the deceleration condition, both methods exhibit a transient decrease in noise reduction concurrent with the falling RPM, recovering to the steady-state level once the RPM stabilizes at approximately 4~s. The RPM-scheduled method consistently outperforms FxLMS during the deceleration phase, with the performance gap most pronounced in the initial stage of deceleration, consistent with the behavior observed under acceleration.

Across all four non-stationary scenarios, the noise reduction curves of the RPM-scheduled method are consistently higher and more stable than those of FxLMS, with the advantage most pronounced under the WOT condition where the RPM rate of change is greatest. Moreover, since the proposed method does not rely on error microphone signals for weight updating, its control output is unaffected by error signal distortion during RPM transients, directly addressing the root cause of performance degradation in conventional adaptive algorithms. These results confirm the practical utility of the proposed method for real-world vehicle acceleration and deceleration scenarios.

\section{Conclusions}

This paper proposed a pretrained RPM-scheduled feedforward active noise control strategy for vehicle engine order noise. To address the inherent limitations of the conventional adaptive notch FxLMS algorithm, namely slow convergence under non-stationary conditions, limited RPM tracking capability, and sensitivity to error signal contamination, the proposed method decouples weight optimization from the real-time control loop. In the offline stage, the adaptive notch FxLMS algorithm is used to construct an RPM-indexed optimal weight library. In the online stage, the instantaneous phase of each target order is extracted via a synchronous I/Q demodulation-based estimator, and control weights are obtained by RPM-indexed interpolation, with the entire process requiring no error microphone participation. Comparative simulations on a real vehicle secondary path model for the 2nd, 4th, and 6th engine orders demonstrate the following. Under steady-state conditions, the proposed method achieves noise reduction comparable to that of the adaptive notch FxLMS algorithm, with differences not exceeding 1~dBA, while exhibiting a markedly faster response due to the absence of a convergence transient. Under non-stationary conditions (WOT acceleration, POT acceleration at two ramp rates, and deceleration), the proposed method maintains a consistently superior noise reduction advantage throughout each RPM transient, with the performance gap most pronounced under the WOT condition where the RPM rate of change is greatest. These results confirm the effectiveness and practical potential of the proposed method for dynamic vehicle driving conditions. Future work will focus on experimental validation on a real vehicle platform.

\bibliographystyle{unsrt}
\bibliography{engine_order_refs}

\end{document}